\documentclass[letterpaper,10pt,conference]{ieeeconf}
\IEEEoverridecommandlockouts
\usepackage[T1]{fontenc}

\usepackage{amsmath,amssymb,amsthm,booktabs,graphicx}
\usepackage{tikz}
\usetikzlibrary{arrows.meta}
\usepackage{microtype,needspace}
\usepackage{cite}

\usepackage[hidelinks]{hyperref}
\hypersetup{pdftitle={Shared Reusable Protection in Household Networks: Exact Epidemic Persistence Exponents},pdfauthor={Abbasali Koochakzadeh and Joseph G. Makin}}
\newtheorem{theorem}{Theorem}
\newtheorem{lemma}{Lemma}
\newtheorem{proposition}{Proposition}
\newtheorem{corollary}{Corollary}
\newtheorem{assumption}{Assumption}
\theoremstyle{remark}
\newtheorem{remark}{Remark}
\newcommand{\one}{\mathbf 1}
\newcommand{\bk}{\boldsymbol k}
\newcommand{\bq}{\boldsymbol q}
\newcommand{\Hcl}{\mathcal H}
\newcommand{\Lcl}{\mathcal L}

\title{Shared Reusable Protection in Household Networks:\\ Exact Epidemic Persistence Exponents}
\author{Abbasali Koochakzadeh and Joseph G. Makin\thanks{The authors are with
the Elmore Family School of Electrical and Computer Engineering, Purdue
University, West Lafayette, IN 47907, USA.
{\tt\small \{akoochak,jgmakin\}@purdue.edu}\newline This work has been submitted to the IEEE for possible publication. Copyright may be transferred without notice, after which this version may no longer be accessible.}}

\begin{document}
\bstctlcite{IEEEexample:BSTcontrol}
\maketitle
\thispagestyle{empty}\pagestyle{empty}

\begin{abstract}
We study SIS epidemics on household networks where members share reusable
protective units. Each unit protects one member at a time, and members
decide when to take or release it through log-linear learning, coupling
protection occupancy to epidemic dynamics. For arbitrary connected household
graphs with fewer units than members in each household, we derive an exact
persistence exponent $b$, measuring the difficulty of escaping the endemic
phase, and characterize long-run infection regimes in a specified joint
rare-event limit. The key mechanism is a voluntary hand-off that isolates a
household's last unprotected infection without waiting for recovery. A bound
on every escape path and an attaining construction show that the gain over
fixed assignment is determined by the largest set of pairwise nonadjacent
households with units. This yields an exact capacity design rule: opening a
new pool can provide twice the exponent reduction of adding a unit to an
existing pool. We characterize the minimum equal-cost investment and prove
that budget feasibility is NP-complete. Count-chain computations show when
sharing and nonadjacent placement shorten outbreaks at fixed epidemic rates,
and identify regimes where degree-first placement performs better.
\end{abstract}

\section{Introduction}
\label{sec:introduction}
Reusable protection serves one person at a time. A spare room can shield
a susceptible household member or isolate an infected one; pooled
respirators offer another example \cite{nasem2019elastomeric,hines2023pool}.
Hines et al. document a shared respirator pool with centralized cleaning
\cite{hines2023pool}. Crowded households often lack spare rooms and isolate
less effectively \cite{ghosh2021crowding,victor2026isolation}. A planner
installs capacity, but occupants decide when to release it. We idealize
protection as bidirectional attenuation and immediate reuse; reprocessing
delays require additional dynamics.

\begin{figure*}[t]
\centering
\includegraphics{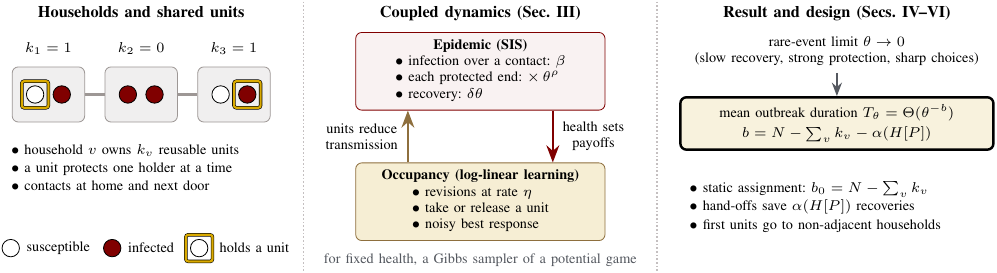}
\caption{Shared household pools couple epidemic and occupancy dynamics.
Protection attenuates transmission, while health changes the incentive to
hold a unit. In the stated rare-event regime, voluntary hand-offs lower the
persistence exponent by $\alpha(H[P])$, yielding a graph-dependent capacity
design rule.}
\label{fig:overview}
\end{figure*}

How do capacity and placement determine outbreak duration when occupants
control occupancy? Infection changes incentives, and occupancy changes
transmission; scarcity adds competition. Long extinction times can make
simulation impractical \cite{ganesh2005topology}, so we analyze the exact
finite-state process. Households form a graph \cite{ball1997households},
with complete contacts within and between adjacent households. Agents
revise occupancy through log-linear learning
\cite{blume1993,marden_shamma2012}. Figure~\ref{fig:overview} summarizes
this feedback.

In a joint rare-event limit \cite{freidlin_wentzell2012,young1993}, the key
move is a \emph{hand-off} (Fig.~\ref{fig:mechanism}). Once a household's
last unprotected infection has healthy neighbors, a susceptible holder can
release without payoff loss and the infected member takes the unit. That
infection need not recover. Adjacent households block each other's
hand-off, so an independence number counts the recoveries saved.

\emph{Contributions.} (i) Theorem~\ref{thm:main} gives the exact duration
exponent $b=N-\sum_vk_v-\alpha(H[P])$, infection odds and phase selection
for general household graphs and capacities. A vertex-cover potential
bounds every escape route; a hand-off route attains it. (ii) Static
assignment has exponent $N-\sum_vk_v$ (Proposition~\ref{prop:static}).
Priority rules have this escape barrier but may suppress endemic entry,
changing seed-averaged duration (Remark~\ref{rem:rules}). (iii)
Corollary~\ref{cor:design} gives marginal gains, the minimum equal-cost
budget and NP-complete feasibility. (iv) Section~\ref{sec:numerics}
separates exponent checks from fixed-rate sharing and placement
comparisons, which reveal finite-rate reversals. We first place the hand-off within existing work.

\section{Related Work}
\label{sec:related}
\emph{Behavior and protection.} Epidemic games couple incentives and
infection risk \cite{huang2022review}; SIS protection and vaccination are
studied in \cite{trajanovski2015protection,hota2019vaccination}. Extensions
address mutation, persuasion, learning and opinions
\cite{maitra2025bivirus,maitra2024persuasion,ye2021,samadi_higher2026}.
Eksin, Shamma and Weitz analyze eradication probability and time, including
infected agents' empathy \cite{eksin_shamma_weitz2017}; our hand-off is a
capacity-constrained counterpart. Hota et al. couple behavior to rationed
vaccination and testing \cite{hota_dynamic2023}. Behavioral feedback,
scarcity and extinction time are therefore established concerns.

\emph{Resource allocation.} Classical interventions favor hubs or bridges
\cite{pastorsatorras2002immunization,salathe2010community,borgs2010antidote};
rate allocation and feedback appear in
\cite{preciado2014,nowzari2016survey,samadi_drl2025,samadi_sir2026}.
Dangerfield, Vyska and Gilligan allocate a shared treatment budget across
SIS subpopulations, yielding a knapsack problem
\cite{dangerfield2019allocation}. Their allocation is fixed initially, and
subpopulations interact through the budget. Quarantine and isolation models
prescribe admission \cite{amador2020quarantine,ahmad_seno2023}. Here
connected households own reusable pools and holders choose release.

\emph{Persistence and learning.} Graph structure governs SIS survival, SIRS
survival on stars, and importation
\cite{ganesh2005topology,gobel_klodt_krejca2026,vanmieghem_cator2012}.
Resistance trees select noisy-learning outcomes
\cite{kandori1993,young1993,freidlin_wentzell2012}. Potential games support
cooperative control and distributed planning
\cite{marden2009cooperative,marden_shamma2012,vande_kamp2023planning};
synchronized learning can accelerate convergence \cite{cdc2022}. Graph
invariants determine low-noise time scales through tilted cutwidth
\cite{montanari_saberi2010} or hard-core critical droplets
\cite{hardcore2018}. Designed potential games can select minimum vertex
covers \cite{chen_zhou2024}.

We derive an exact exponent for coupled infection and autonomous occupancy
of rival reusable pools. The term $\alpha(H[P])$ follows from a bound on
\emph{every} escape path and an attaining voluntary hand-off construction.
The formula determines exponent-level investment; finite-rate optimal
design remains separate. Section~\ref{sec:model} makes these ingredients precise on one
rare-event scale.

\section{Problem Formulation}
\label{sec:model}
\emph{Notation.} For a graph $H$ and a vertex set $S$, $H[S]$ denotes the
induced subgraph. The independence number $\alpha(\cdot)$ is the largest
number of pairwise non-adjacent vertices, and $\tau(\cdot)$ is the vertex
cover number. The set $N_H(v)$ contains the neighbors of $v$, and
$N_H[v]=N_H(v)\cup\{v\}$. We write $[x]_+=\max\{x,0\}$. The symbol
$\one_{\{\cdot\}}$ is an indicator, $\one_A$ is the indicator vector of a
set $A$, $\one$ is the all-ones vector, and $e_v$ is the $v$th unit vector.
For positive functions of $\theta$, $f=\Theta(g)$ means that $f/g$ stays
between positive constants as $\theta\to0$.

\emph{Households and units.} Let $H=(W,F)$ be a connected simple graph on
$m\ge2$ households. Household $v$ has a set $V_v$ of $n_v\ge2$ members and
$k_v$ units, with $0\le k_v\le n_v-1$, so some member is always
unprotected. We write $N=\sum_v n_v$, $|\bk|=\sum_v k_v$ and
$P=\{v:k_v\ge1\}$. The contact graph $G$ joins two distinct agents if
their households coincide or are adjacent in $H$. Agent $i$ has health
$x_i\in\{0,1\}$, where $1$ means infected, and occupancy $a_i\in\{0,1\}$,
where $1$ means that it holds a unit. At most $k_v$ members of household
$v$ hold a unit. A held unit protects in both directions, since it shields
a susceptible holder and isolates an infected one. Agent $i$ perceives the
payoff
\begin{equation}
 U_i(x,a)=-c\,a_i-\sum_{j\in N_G(i)}\one_{\{x_i\ne x_j\}}\,\ell_{a_i+a_j},
 \label{eq:payoff}
\end{equation}
with $c>0$ and $\ell_0>\ell_1>\ell_2\ge0$. A contact is \emph{discordant}
when its endpoints differ in health. Susceptible agents thus avoid
exposure, and infected agents avoid exposing others
\cite{eksin_shamma_weitz2017}. Let $u=\ell_0-\ell_1$ and
$w=\ell_1-\ell_2$. Taking a unit changes $U_i$ by $\phi_i-c$, where
$\phi_i=u\,y_i^0+w\,y_i^1$. Here $y_i^0$ and $y_i^1$ count the discordant
contacts of $i$ whose other endpoint is unprotected or protected, respectively. These payoffs drive occupancy over time.

\emph{Occupancy learning.} The state $z=(x,a)$ is a continuous-time Markov
chain. Each agent revises at rate $\eta$. It proposes to flip $a_i$ and
accepts with probability $1/(1+e^{-\lambda\Delta U_i})$, where
$\Delta U_i$ is the change in its payoff and $\lambda>0$ is the logit
sensitivity. A release is always feasible, and taking a unit requires a
free unit in the household. Because each agent compares only its two
occupancy levels, this rule is both log-linear learning and its binary
variant \cite{marden_shamma2012}. For fixed health $x$, $U_i$ and the
following potential change equally under each flip:
$\Phi_x(a)=-c\sum_ia_i-\sum_{\{i,j\}\in G}\one_{\{x_i\ne x_j\}}\ell_{a_i+a_j}$.
The game is a potential game, and the rule is its Gibbs sampler: feasible
occupancies have weights proportional to $e^{\lambda\Phi_x(a)}$,
concentrating on potential maximizers as $\lambda$ grows
\cite{blume1993,marden_shamma2012}. Indeed, a flip to $a'$ has $\Delta U_i=\Phi_x(a')-\Phi_x(a)$, so accepting
it with probability $e^{\lambda\Phi_x(a')}/(e^{\lambda\Phi_x(a)}+e^{\lambda\Phi_x(a')})$
redraws $a_i$ from its conditional law given the others, which is one
Gibbs-sampler step. Health changes reshape $\Phi_x$; resistances compare the rarities of
epidemic and occupancy moves. Occupancy in turn shapes transmission, specified next.

\emph{Infection dynamics.} For $\theta\in(0,1)$, a susceptible agent is
infected at rate
\begin{equation}
 \sigma\theta^{s}+\beta\sum_{j\in N_G(i):\,x_j=1}\theta^{\rho(a_i+a_j)},
 \label{eq:hazard}
\end{equation}
and an infected agent recovers at rate $d=\delta\theta$. The constants
$\beta,\eta,\delta,\sigma$ are positive, and $\lambda=\kappa\log(1/\theta)$.
Health changes leave occupancy unchanged, and a released unit is
immediately available. Recovery is thus slow, importation is rare, and best
responses sharpen. Each protected endpoint attenuates a contact by
$\varepsilon=\theta^\rho$. One parameter $\theta$ sets the scale of all
rare events, and the exponents $\rho$, $\kappa$ and $s$ set their relative
strength, as is standard in stochastic stability
\cite{freidlin_wentzell2012,young1993}. Section~\ref{sec:numerics} fixes
the rates instead. The \emph{resistance} $\mathrm{res}(z\to z')$ of a
transition is the exponent of $\theta$ in its rate. It equals
$\kappa[c-\phi_i]_+$ for taking a unit, $\kappa[\phi_i-c]_+$ for a
release, $1$ for a recovery, and $\min\{s,\min_{j\in N_G(i):\,x_j=1}\rho(a_i+a_j)\}$
for an infection, with an empty inner minimum equal to $+\infty$.
The resistance of a path is the sum over its
transitions, and it measures how rare the path is. We can now state the question.

\emph{Problem.} Given $H$ and the capacities $\bk$, we seek the mean
duration of an outbreak started by one infection and the stationary
infection odds as $\theta\to0$. We also ask how both depend on where the
units are placed.

\begin{assumption}\label{ass:main}
$c\ge u$, $\kappa(2u-c)\ge1$, $\rho\ge1$ and $s>1$.
\end{assumption}

A holder whose sole discordant neighbor is unprotected can release
without payoff loss, also when $c=u$. With two such contacts,
release has resistance at least one, so $2u>c$. Protected transmission
has resistance at least that of recovery ($\rho\ge1$); their actual rates
also depend on $\beta$ and $\delta$. Importation has greater resistance
than recovery ($s>1$). No comparison between $w$ and $c$ is required.
For $(u,\kappa)=(2,1)$, the incentive region is $2\le c\le3$.
Remark~\ref{rem:necessity} gives examples outside this sufficient regime.
All asymptotic constants may depend on the fixed network and parameters. Next, we locate the long-lived configurations and price the escape from
the endemic one.

\section{Persistence Exponent}
\label{sec:law}
\begin{figure}[t]
\centering
\includegraphics{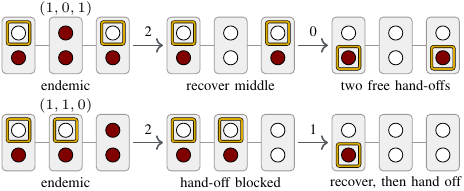}
\caption{Cheapest escape from the endemic phase on a path of three
two-person households, with one unit per owning household. Arrow labels
are resistances. With units at both ends (top), the middle household
recovers and both ends hand off for free, so $b=2$. With adjacent units
(bottom), a holder still sees two infected contacts after the empty
household recovers, so one more recovery is needed and $b=3$.}
\label{fig:mechanism}
\end{figure}

\emph{Proof outline.} Lemma~\ref{lem:phases} identifies the long-lived
configurations, which form an endemic phase and a disease-free phase.
Lemma~\ref{lem:barrier} computes the barrier between them. A potential
function gives the lower bound, and the hand-off route of
Fig.~\ref{fig:mechanism} attains it. Lemma~\ref{lem:renewal} links outbreak
duration to stationary infection odds at any rates. Theorem~\ref{thm:main}
combines the three through the Markov chain tree theorem.

The counts are the numbers of unprotected and protected, susceptible and
infected members of each household. Permuting members within a household
maps transitions to transitions with equal rates. Summing rates into each
count block is therefore independent of the labelled representative,
proving exact lumping. Permutation-invariant
quantities, such as the probability of $\{I>0\}$ with $I=\sum_ix_i$ and the
mean outbreak duration, are the same for both chains. Recurrent classes,
paths and trees below refer to the count chain. A state is \emph{high} if
every unprotected agent is infected and \emph{low} if every unprotected
agent is susceptible. Each household keeps an unprotected member because
$k_v<n_v$. In a high or low state, a \emph{discordant holder} is a holder
whose health differs from that of its household's unprotected members,
and the other holders are concordant. Let $D$ be the state with everyone
susceptible and no unit held, and let $J$ be the state with everyone
infected and no unit held. We first identify where the chain lingers when $\theta$ is small.

\begin{lemma}[Phase structure]\label{lem:phases}
Under Assumption~\ref{ass:main}, every recurrent class of the
zero-resistance dynamics of the count chain consists of high states or of
low states, and the number $q_v$ of discordant holders of each household is
constant on it. There is exactly one high class $\Hcl_{\bq}$ and one low
class $\Lcl_{\bq}$ for each vector $\bq$ with $0\le q_v\le k_v$, and
$\Hcl_{\boldsymbol0}=\{J\}$, $\Lcl_{\boldsymbol0}=\{D\}$. Moreover:
(a) every path between two distinct classes has resistance at least one;
(b) every path from $D$ to another class has resistance at least $s$,
and $D\to J$ costs $s$;
(c) if $q_v<k_v$, some path $\Hcl_{\bq}\to\Hcl_{\bq+e_v}$ costs one;
if $q_v>0$, some path $\Lcl_{\bq}\to\Lcl_{\bq-e_v}$ costs one.
\end{lemma}

\begin{proof}
Zero-resistance transitions are infections across contacts with two
unprotected endpoints and revisions that do not lower the mover's payoff.
None of them reduces the number of infected agents, so health is constant
on a recurrent class. The unprotected agents induce a connected subgraph of
$G$, because every household has one and contacts are complete within and
between adjacent households. If two of them had different health, a
zero-resistance infection would leave the class with no way back. Hence all
unprotected agents share one health.

A discordant holder sees at least one unprotected discordant contact at
home and one in an adjacent household, because $H$ is connected and
$m\ge2$. So $\phi_i\ge2u$, and its release costs at least
$\kappa(2u-c)\ge1$. The counts $q_v$ are therefore invariant. The
discordant contacts of a concordant agent are the discordant holders of its
own and adjacent households, so its value of a unit is $wQ_v$ with
$Q_v=\sum_{v'\in N_H[v]}q_{v'}$. If $h_v$ counts concordant holders, its feasible interval is
$0\le h_v\le k_v-q_v$. Zero-cost moves drive it to $0$ when $wQ_v<c$,
to $k_v-q_v$ when $wQ_v>c$, and connect the entire interval when
$wQ_v=c$. The product of these singleton or interval sets is exactly one
closed communicating class per phase and $\bq$. In $D$ and $J$ every $Q_v=0$, so no unit is
held.

(a) Consider a path that starts in a class and its first health change or
discordant release. A recovery costs one, an importation costs $s>1$, an
infection through a protected endpoint costs at least $\rho\ge1$, and a
discordant release costs at least one. A zero-resistance infection is
impossible, because all unprotected agents still share one health. Other
transitions keep the health and $\bq$, so they cannot reach another class.
(b) Every recurrent class other than $D$ contains an infected agent,
because in a disease-free state every holder has $\phi_i=0<c$ and releases
for free. Leaving the basin of $D$ therefore needs a first infection,
which can only be an importation. An imported infection of an unprotected
agent can spread to all members before any acquisition, reaching $J$
at no additional resistance.
(c) In $\Hcl_{\bq}$, recover an infected holder of household $v$ if one
exists. Otherwise the pool has a free unit, and we recover an unprotected
member instead. This member then sees an unprotected infection at home,
since $n_v-q_v\ge2$, and one in an adjacent household, so it acquires the
free unit at zero cost. Either way $q_v$ increases by one at cost one, and
concordant holders readjust for free. In $\Lcl_{\bq}$, recovering a
discordant holder, which is infected, costs one and lowers $q_v$.
\end{proof}

Lemma~\ref{lem:phases} links the classes within each phase by unit-cost
steps; what remains is the price of moving between phases. Capacity enters through the escape from the high to the low phase.
Fig.~\ref{fig:mechanism} shows the cheapest escape on a path of three
two-person households. Recoveries are paid one at a time, but the last
infection of a household need not recover. Once its neighbors are healthy,
a susceptible holder sees a single discordant contact and releases at zero
cost, because $c\ge u$. The infected member then takes the unit at zero
cost, because $2u>c$. Two adjacent households would block each other,
because each holder would still see two unprotected infections. Hand-offs
therefore save at most $\alpha(H[P])$ recoveries.

\begin{lemma}[Escape barrier]\label{lem:barrier}
Under Assumption~\ref{ass:main}, every path from a high state to a low
state has resistance at least
\begin{equation}
 b(\bk)=N-|\bk|-\alpha(H[P]),
 \label{eq:barrier}
\end{equation}
and a path from $\Hcl_{\bk}$ to $\Lcl_{\one_A}$ attains it, where
$A=P\setminus C$ for a minimum vertex cover $C$ of $H[P]$.
\end{lemma}

\begin{proof}
Let $j_v$ count the unprotected susceptible members of household $v$. Call
$v\in P$ \emph{unfinished} if $j_v<n_v-k_v$. Such a household holds an
unprotected infection, because it has at least $n_v-k_v$ unprotected
members. Let $Y(z)$ be the set of unfinished households, and let
\begin{equation*}
\begin{aligned}
 V(z)={}&\textstyle\sum_{v\notin P}j_v+\sum_{v\in P}\min\{j_v,n_v-k_v-1\}\\
 &+\tau(H[P])-\tau(H[Y(z)]).
\end{aligned}
\end{equation*}
We prove $\mathrm{res}(z\to z')\ge V(z')-V(z)$ for every transition. The
capped counts measure progress toward removing unprotected infections; the
cover term accounts for adjacent unfinished households. If no $j_v$
increases, $V$ cannot increase: a decrease can only add $v$ to $Y$, which
cannot lower its cover number.

Only an unprotected recovery or a susceptible holder's release increases
$j_v$, by one. Recovery has resistance one. If $v\notin P$, only recovery
is possible and $V$ rises by one. If $v\in P$ and $j_v\le n_v-k_v-2$, $V$
rises by one; a releasing holder sees at least two unprotected infections at
home and pays $\kappa(2u-c)\ge1$.

At $j_v=n_v-k_v-1$, the move removes $v$ from $Y$. Deleting one vertex
lowers the cover number by at most one. A drop requires an unfinished
neighbor, giving the releasing holder one unprotected infection at home and
one next door, again costing at least one. If $j_v\ge n_v-k_v$, $V$ is
unchanged.

High states have $j\equiv0$ and $Y=P$, so $V=0$. Low states have
$Y=\emptyset$ and $j_v\ge n_v-k_v$, so
$V=\sum_{v\notin P}n_v+\sum_{v\in P}(n_v-k_v-1)+\tau(H[P])=b(\bk)$,
since $|P|-\tau(H[P])=\alpha(H[P])$. The transition inequalities telescope
along every path, including paths that backtrack, giving total resistance at
least $b(\bk)$.

For attainment, start in $\Hcl_{\bk}$, where every unit is held by a
susceptible member. Recover $n_v-k_v-1$ unprotected agents in every
household, and the last one in every household of
$C'=(W\setminus P)\cup C$. The total cost is $N-|\bk|-m+|C'|=b(\bk)$.
Every household of $C'$ is now disease-free. Each $v\in A$ has one
unprotected infection and only disease-free neighbors, because $A$ is
independent and $C'$ contains all its neighbors. In each $v\in A$, perform
the hand-off of Fig.~\ref{fig:mechanism}. A susceptible holder sees one
discordant contact and releases, since $c\ge u$. The infected member sees
unprotected susceptible agents at home and next door and takes the unit,
since $2u>c$. The remaining healthy holders in $v$ see only this protected infection.
If $w<c$ they release freely; if $w=c$ they communicate freely; if $w>c$
they retain their units, as required by the low class. Concordant agents
in all other households readjust to their phase-class occupancy without
changing $\bq$. The resulting state lies in $\Lcl_{\one_A}$.
\end{proof}

Lemma~\ref{lem:barrier} prices the escape in resistance; to turn this
price into a duration, we relate durations to stationary odds. At fixed rates, the persistence of outbreaks and the stationary infection
probability are linked by a renewal identity. Let $\pi$ be the stationary
law of the chain ($\pi_\theta$ in Theorem~\ref{thm:main}), and let $\nu$ be
the importation rate per susceptible. Let $p=\pi(I>0)$, and let $\mu$ be the
stationary law of occupancy while everyone is healthy. Finally, let $T$ be
the mean time to extinction after one infection placed uniformly at
random, with occupancy drawn from $\mu$ and no further importation.

\begin{lemma}[Renewal identity]\label{lem:renewal}
For any finite positive rates with $\nu>0$, there is a probability vector
$\chi$ on disease-free states such that
\begin{equation}
 \frac{p}{1-p}=N\nu\sum_{z}\chi(z)\,g(z),
 \label{eq:renewal}
\end{equation}
where $g(z)$ is the expected calendar duration of the next outbreak when the
disease-free period starts at $z$, including later imports. As
$\nu\to0$ with other rates fixed, $p=N\nu T+O(\nu^2)$.
\end{lemma}

\begin{proof}
Order states as disease-free ($\mathcal D$) and infected ($\mathcal E$),
and write the generator as
$\left[\begin{smallmatrix}\Gamma-\Lambda I&\Lambda\Sigma\\ B&M\end{smallmatrix}\right]$.
Here $\Lambda=N\nu$, $\Gamma$ is the occupancy generator, $\Sigma$ is the
uniform seed kernel, $B$ is the extinction block, and $M$ is the transient
infected block. Both inverses below exist: $\Gamma$ is irreducible on
healthy occupancies and recovery gives every infected state a path to
$\mathcal D$. Stationarity gives $\pi_{\mathcal E}=\Lambda\pi_{\mathcal
D}\Sigma(-M)^{-1}$ and $\pi_{\mathcal D}(\Lambda I-\Gamma)=\pi_{\mathcal
E}B$, whose row sum is $\Lambda(1-p)>0$. Thus the normalized nonnegative
extinction flux $\chi=\pi_{\mathcal E}B/[\Lambda(1-p)]$ is a probability
vector; it yields \eqref{eq:renewal} with $g=\Lambda(\Lambda
I-\Gamma)^{-1}\Sigma(-M)^{-1}\one$. As $\nu\to0$, $\Lambda(\Lambda
I-\Gamma)^{-1}=\one\mu+O(\nu)$ and $(-M)^{-1}$ changes by $O(\nu)$, so
$g=T\one+O(\nu)$.
\end{proof}

Lemmas~\ref{lem:phases}--\ref{lem:renewal} give the classes, the escape cost
and the odds--duration link; the tree theorem combines them.

\begin{theorem}[Persistence exponent]\label{thm:main}
Under Assumption~\ref{ass:main}, let $b=b(\bk)$ from \eqref{eq:barrier}.
A state is stochastically stable if its limiting stationary probability
is positive.
\begin{enumerate}
\item[(i)] The stationary infection odds satisfy
$\pi_\theta(I>0)/\pi_\theta(I=0)=\Theta(\theta^{s-b})$. The disease-free
state $D$ is the unique stochastically stable state if $s>b$. If $s<b$,
only endemic (high) states are stochastically stable, the infection
probability tends to one, and the limiting mean infected fraction is at
least $1-|\bk|/N$. At $s=b$, $D$ and at least one high class are stochastically stable.
\item[(ii)] Consider an outbreak started by one uniformly placed infection
without importation, with occupancy drawn from its disease-free stationary
law. Its mean duration satisfies $T_\theta=\Theta(\theta^{-b})$.
\end{enumerate}
\end{theorem}

\begin{proof}
(i) Choose a fixed $C$ above the uniformly bounded exit rates.
Uniformization $P_\theta=I+Q_\theta/C$ preserves the stationary law and
off-diagonal resistances. Every nonzero rate is $\Theta(\theta^t)$, so each
tree weight is $\Theta(\theta^{\mathrm{cost}})$. By the Markov chain tree
theorem \cite{freidlin_wentzell2012,young1993}, class mass is
$\Theta(\theta^{\gamma(X)-\min\gamma})$, where $\gamma(X)$ is the minimum
summed minimal path resistance over spanning in-trees of the classes rooted
at $X$. Let $K=2\prod_v(k_v+1)$ be the number of
classes. A tree rooted at $D$ has $K-1$ edges, each costing at least one by
Lemma~\ref{lem:phases}(a). One of them leads from a high to a low class and
costs at least $b$ by Lemma~\ref{lem:barrier}, so $\gamma(D)\ge K-2+b$.
Routing every high class to $\Hcl_{\bk}$ by the unit steps of
Lemma~\ref{lem:phases}(c), $\Hcl_{\bk}$ to $\Lcl_{\one_A}$, and every low
class to $D$ by unit deletions attains $K-2+b$. A tree rooted at a high
class contains an edge out of $D$, costing at least $s$, and $K-2$ further
edges, so it costs at least $s+K-2$. Rooting at $\Hcl_{\bk}$ with $D\to J$,
the high unit steps and the low deletions attains this cost. A tree rooted
at an infected low class contains both an edge out of $D$ and a
high-to-low edge. It therefore costs at least $s+b+K-3>\gamma(D)$, since
$s>1$. Hence $\min_{\Hcl}\gamma-\gamma(D)=s-b$, and the selection
statements follow. Also $b\ge\tau(H)\ge1$, so infected low roots cannot
beat the minimum high root. To treat a transient root, reroot its full
state tree along a zero-cost path to a recurrent class. Such a tree must
exit that class by a positive-cost edge. Continue rerooting within the
zero-cost communicating class until that exit is deleted: the cost falls
strictly. Transient states therefore have zero limiting mass. Free moves
never cure, so an infected transient reaches an infected class and a
disease-free transient reaches $D$. Their weights cannot change either
leading exponent when summing the odds. A high state has at most $|\bk|$ susceptible
agents, namely the discordant holders, which gives the prevalence bound.

(ii) The duration $T_\theta$ does not involve importation. Fix $\theta$ and
let the importation rate be $\nu$ per susceptible. By the tree theorem for
continuous-time chains \cite{freidlin_wentzell2012}, the odds equal
$P_{\mathcal E}(\nu)/P_{\mathcal D}(\nu)$. Both are polynomials in $\nu$
whose coefficients are sums of products of the other rates. Moreover,
$P_{\mathcal E}(0)=0<P_{\mathcal D}(0)$, because the disease-free states
form the only closed class at $\nu=0$. By Lemma~\ref{lem:renewal} the odds
are $N\nu T_\theta+O(\nu^2)$. Writing
$P_{\mathcal E}(\nu)=\sum_{j\ge1}\Xi_j\nu^j$ and
$P_{\mathcal D}(\nu)=\sum_{j\ge0}\Psi_j\nu^j$, this gives
$\Xi_1=NT_\theta\Psi_0$. Every rate is $\Theta(\theta^t)$ for a fixed
$t\ge0$. For instance, a logit acceptance probability
$1/(1+\theta^{\kappa\Delta})$, with $\Delta$ the payoff change, is
$\Theta(\theta^{\kappa[-\Delta]_+})$, including $\Delta=0$. Every
coefficient is a finite sum of positive products. It is therefore either
identically zero or satisfies $\Xi_j=\Theta(\theta^{\xi_j})$ and
$\Psi_j=\Theta(\theta^{\psi_j})$. Take $\nu=\theta^s$ with
$s>\max\{1,\max_{j\ge2}\frac{\xi_1-\xi_j}{j-1},
\max_{j\ge1}\frac{\psi_0-\psi_j}{j}\}$, where the maxima run over nonzero
coefficients. This threshold does not depend on $\theta$. Then
$P_{\mathcal E}(\theta^s)=\Theta(\Xi_1\theta^s)$ and
$P_{\mathcal D}(\theta^s)=\Theta(\Psi_0)$, so the odds are
$\Theta(\theta^sT_\theta)$. By (i) they are also $\Theta(\theta^{s-b})$,
hence $T_\theta=\Theta(\theta^{-b})$. Here $s$ is auxiliary: $T_\theta$
excludes importation. The fixed-$\theta$ expansion identifies a coefficient
only; its remainder is never used along $\nu=\theta^s$.
\end{proof}

The exponent $b$ counts the recoveries that an escape must pay. Without
hand-offs, all $N-|\bk|$ agents left unprotected by full pools must
recover. Hand-offs isolate $\alpha(H[P])$ of these last infections instead. To isolate what sharing adds, we next fix the holders, which removes the
hand-off.

\begin{proposition}[Static assignment]\label{prop:static}
Keep \eqref{eq:hazard}, $\rho\ge1$ and $s>1$, but fix $k_v$ holders in
each household. Define $D_{\rm static}$ as all agents healthy with these
holders. The high-to-low barrier is $b_0=N-|\bk|$, and
Theorem~\ref{thm:main} holds with $b_0$ and $D_{\rm static}$ in place of
$b$ and $D$. Strategic/static ratios of both duration and stationary
infection odds are $\Theta(\theta^{\alpha(H[P])})$.
\end{proposition}

\begin{proof}
Let $V_0$ count unassigned susceptible agents. Only their recoveries
increase $V_0$, each by one at cost one. It rises from $0$ in a high
state to $b_0$ in a low state, bounding every escape. Recover all
unassigned agents from a high state whose assigned agents are susceptible
to attain $b_0$ at $D_{\rm static}$.

Zero-cost infections affect only unassigned agents; they induce a connected
graph. Each phase and vector of discordant assigned counts therefore gives
one singleton count class, with $K=2\prod_v(k_v+1)$. Recovering an assigned
agent raises a high-class count or lowers a low-class count by one at cost
one. A seed in an unassigned agent reaches the high class with all assigned
agents susceptible at cost $s$. These routes give minimum tree costs
$K-2+b_0$ at $D_{\rm static}$ and $s+K-2$ over high roots. An infected low
root costs at least $s+b_0+K-3$; since $b_0\ge m\ge2$, it cannot minimize.
Zero-path rerooting removes transient roots as in Theorem~\ref{thm:main}(i).
Thus the odds have exponent $s-b_0$. The healthy occupancy law is a point
mass, and the same nonnegative tree-polynomial expansion gives
$\Xi_1=NT_\theta\Psi_0$ for the uniform seed. The fixed auxiliary-$s$
argument in part (ii) yields duration exponent $b_0$ and the stated ratios.
\end{proof}

\begin{remark}[Planned allocation]\label{rem:rules}
Fixed holders cannot hand off, but a planner could reassign units as
health changes. Voluntary hand-offs lower the escape barrier. Instantaneous
\emph{shield-first} and \emph{isolate-first} rules instead prioritize
susceptible and infected members. Their unprotected susceptible counts
are $[S_v-k_v]_+$ and $[S_v-[k_v-I_v]_+]_+$, respectively, where
$S_v+I_v=n_v$. Only recoveries increase these counts, by at most one, giving lower
bound $N-|\bk|$. Shield-first attains it by starting with $k_v$
susceptibles per household and recovering its $n_v-k_v$ infections.
Isolate-first starts with everyone infected and recovers $n_v-k_v$
members per household until all remaining infections fit in the pool.
Thus both rules have that escape barrier.

This is not their seed-averaged duration exponent: isolating a seed can
make entry into the high phase rare. On a four-household path with
$n_v=2,k_v=1$, isolate-first has barrier $4$ but duration exponents
$4,3,2,1$ at $\rho=1,2,3,4$, whereas strategic occupancy has exponent $2$.
The health-count chain has one high and $16$ low classes. For a large
auxiliary $s$, their minimum tree costs are $19$ at the healthy state,
$s+\rho+14$ at the high class, and $s+18$ over infected low classes.
The same coefficient argument gives the four exponents. These finite
examples demonstrate entry versus escape, rather than a general
priority-rule duration theorem. Active allocation can also improve escape:
isolate a household when its infections fit in the pool, otherwise shield.
For two adjacent three-person households with one unit each, this gives
barrier $2$, versus strategic $b=3$.
\end{remark}

\begin{remark}[Outside the operating regime]\label{rem:necessity}
The strategic results above assume Assumption~\ref{ass:main}. The following examples show failures outside the sufficient regime;
they do not establish that every condition is necessary on every graph.
For two adjacent
four-person households with two units each and $(u,w,\kappa,\rho,s)=(2,1,1,1,11/4)$, the
barrier is $5/2$ at $c=7/2$ and $7/2$ at $c=3/2$, whereas
\eqref{eq:barrier} gives $3$. When $\rho<1$,
an infection through a protected contact is cheaper than a recovery, and
the high classes can form a deeper basin. Consider a triangle of households of
sizes $(3,3,2)$ with capacities $(2,0,0)$, $(u,w,c,\kappa)=(2,1,11/4,1)$
and $\rho=1/2$. Its barrier is still $5$, but the endemic phase is selected
at $s=11/2$. On the path of Fig.~\ref{fig:mechanism} with
$\rho\in\{1/2,3/4\}$, the persistence exponents are $b+c_{\bk}(1-\rho)$,
with $c_{\bk}=2,3,4$ for capacities $(1,0,0)$, $(1,1,0)$ and $(1,0,1)$,
respectively, at $(u,w,c,\kappa)=(2,1,11/4,1)$.
\end{remark}

\begin{remark}[Heterogeneous rates]\label{rem:hetero}
Equal rate constants, by contrast, are not needed. Let the transmission, recovery and revision constants differ across
contacts, agents or households, remaining strictly positive, fixed and
$\theta$-independent. Work on labelled states, since arbitrary agent
heterogeneity need not lump. Every transition keeps its resistance. Each product in the
Markov chain tree theorem on labelled states therefore changes by a
bounded factor, and so do the odds, $\Xi_1$, $\Psi_0$ and
$T_\theta=\Xi_1/(N\Psi_0)$ in the proof of Theorem~\ref{thm:main}. Hence
$b$ and both exponents are unchanged. We checked this on the path of
Fig.~\ref{fig:mechanism} with household recovery constants $(0.5,1,2)$ and
revision constants $(2,0.5,1)$. The last secants, over $\theta\in[2^{-18},2^{-16}]$, are
$3.031$, $2.001$ and $4.000$ for barriers $3$, $2$ and $b_0=4$.
\end{remark}

\begin{figure}[t]
\centering
\includegraphics{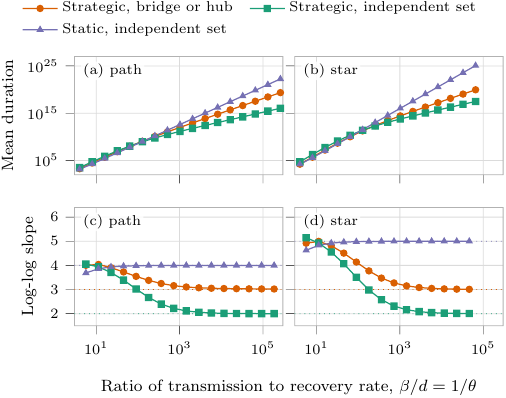}
\caption{Numerical mean outbreak durations (a,b) and successive-point
log-log secants (c,d), plotted at geometric-mean abscissae, along $d=\varepsilon=\theta$, $\eta=\beta=1$ and
$\lambda=\log(1/\theta)$. Raising $1/\theta$ also strengthens protection
and sharpens choices. On the path, units sit in $(1,1,0)$, which includes
the bridge, or in the independent set $(1,0,1)$, and static assignment uses
$(1,0,1)$. On the star, units sit in the hub and two leaves or in the three
leaves, and static assignment uses the leaves. Dotted lines mark the
predicted barriers.}
\label{fig:exponents}
\end{figure}

\begin{figure*}[t]
\centering
\includegraphics{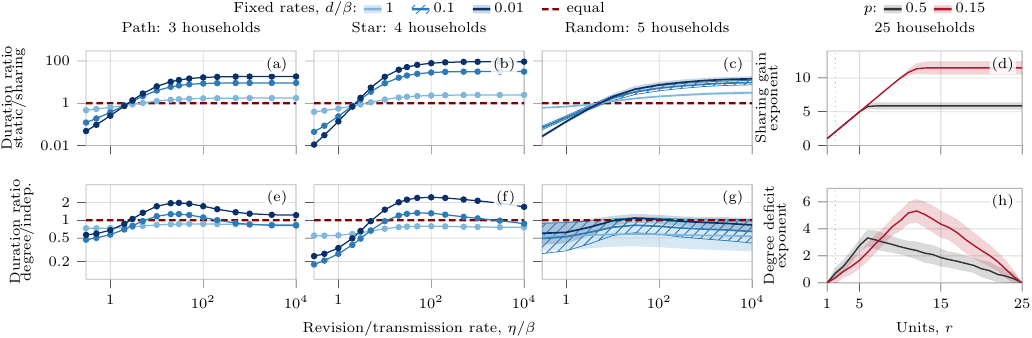}
\caption{Fixed-rate duration ratios (a--c,e--g) and rare-event exponents
(d,h), with two-person households. In (a--c,e--g), $\varepsilon=1/16$,
$\lambda=\log16$; ratios above one favor sharing (top) or independent-set
placement (bottom). The top row compares static with strategic occupancy of
the same independent-set placement. The bottom compares degree-first with
independent-set placement: $(1,1,0)$ versus $(1,0,1)$ on the path, and hub
plus two leaves versus three leaves on the star. In (c,g), lines are
geometric means over $60$ connected $G(5,1/2)$ draws, with bands
$\exp(\operatorname{mean}(\log R)\pm\operatorname{sd}(\log R))$. Panels
(d,h) show mean ratio exponents over $40$ connected $G(25,p)$ draws per
$p$, with one-s.d. bands (dotted line: two units). For each graph the ratio
is $\Theta(\theta^{-y})$. Bands use population s.d.s across graphs, not
confidence intervals.}
\label{fig:regime}
\end{figure*}

\section{Capacity Design}
\label{sec:design}
Since $b$ depends on the capacities only through $|\bk|$ and
$\alpha(H[P])$, capacity design becomes a graph problem at the exponent level.
\Needspace{6\baselineskip}
\begin{corollary}[Capacity design]\label{cor:design}
Under Assumption~\ref{ass:main}:
\begin{enumerate}
\item[(a)] A unit added to a household in $P$ lowers $b$ by one, so all
placements of $r$ units with support $P$ have the same exponents. Giving a first
unit to $v\notin P$ lowers $b$ by
$1+\alpha(H[P\cup\{v\}])-\alpha(H[P])\in\{1,2\}$. In general,
$P\mapsto\alpha(H[P])$ is neither submodular nor supermodular.
\item[(b)] Over strictly underfull capacities, $b\ge\tau(H)$, with equality
at $k_v=n_v-1$ for all $v$. Disease-free selection is achievable if and
only if $s>\tau(H)$.
\item[(c)] From an empty baseline with equal unit costs, the least number giving
$s>b$ is
\begin{equation}
 r^\star=\min\{r\in\mathbb Z_{\ge0}:\ r+\min\{r,\alpha(H)\}>N-s\},
 \label{eq:budget}
\end{equation}
A feasible solution exists exactly when $r^\star\le N-m$. It is attained by giving one unit to each
household of a maximum independent set before placing any other unit.
\item[(d)] Deciding whether some admissible $\bk'\ge\bk$ with
$|\bk'|-|\bk|\le r$ satisfies $s>b(\bk')$ is NP-complete for integer sizes, capacities and budgets, and rational
$s$, encoded in binary.
\end{enumerate}
\end{corollary}

\begin{proof}
(a) Substitute into \eqref{eq:barrier}, and note that adding a vertex
raises an independence number by zero or one. On a path $v_1v_2v_3$,
adding $v_3$ to $\{v_2\}$ leaves $\alpha$ at one, while adding it to
$\{v_1,v_2\}$ raises it to two. Adding $v_2$ to $\{v_1\}$ or to
$\emptyset$ gives increments zero and one. Neither inequality of
diminishing or increasing returns therefore holds.
(b) $b=\sum_v(n_v-k_v-1)+m-\alpha(H[P])\ge m-\alpha(H)=\tau(H)$, with
equality at $k_v=n_v-1$.
(c) A design with $r$ units provisions at most $r$ households, so
$\alpha(H[P])\le\min\{r,\alpha(H)\}$ and $b\ge N-r-\min\{r,\alpha(H)\}$.
Giving one unit to each of $\min\{r,\alpha(H)\}$ households of a maximum
independent set, and placing the other units anywhere admissible, attains
the bound, because adding households never lowers $\alpha(H[P])$.
(d) Let $P'$ be the set of households that own units under $\bk'$. A
capacity vector together with an independent set of $H[P']$ of size
exceeding $N-|\bk'|-s$ is a certificate. For hardness, take an instance
$(H',j)$ of the NP-complete independent-set problem
\cite{garey_johnson1979}, with $2\le j<|H'|$; excluded boundary cases are polynomially decidable.
Adding a vertex adjacent to
all others gives a connected graph $H$ on $m=|H'|+1$ vertices, which has an
independent set of size $j$ if and only if $H'$ has one. Take $n_v=2$,
$\bk=0$, $r=j$ and $s=N-2j+1/2\ge9/2>1$. By (c), budget $j$ suffices if and only
if $\alpha(H)\ge j$.
\end{proof}

From scratch, the planner's problem at the level of exponents is thus a
maximum independent set problem. Bipartite graphs admit matching-based
solutions, and chordal graphs admit polynomial-time independent-set
algorithms \cite{hopcroft_karp1973,gavril1972}. The first $\alpha(H)$ units are
each worth two on an independent set, and later units are worth one.
Within $P$, placement acts through prefactors. On paths and stars the
exponents favor the periphery over the bridge or hub, whereas classical
advice protects hubs and bridges
\cite{pastorsatorras2002immunization,salathe2010community,borgs2010antidote}.
Section~\ref{sec:numerics} shows when each advice is right.

\section{Numerical Results}
\label{sec:numerics}
We distinguish exponent checks from comparisons at fixed epidemic rates;
sharing and independent-set placement need not help in every regime.

\emph{Setup and verification.} We solve the exact count-chain absorption
equations numerically, using subtraction-free GTH-type elimination
\cite{gth1985}. Production arithmetic is floating point. An independent
rational implementation agrees within $6\times10^{-16}$ on four benchmarks,
including duration $1.18\times10^{25}$; this is validation, not a certified
error bound for every run. We set $\beta=1$ and $(u,w,c)=(2,1,11/4)$.
The baseline fixed-rate comparisons use $\varepsilon=1/16$ and
$\lambda=\log16$, with all epidemic parameters held unchanged between
designs. Path and star households have two members. The random ensemble
contains the first $30$ connected $G(5,1/2)$ draws for each of seeds $11$
and $12$, including $14$ coincident placement choices. The independent-set
rule maximizes $\alpha(H[P])$, then total degree; the degree rule reverses
these priorities; remaining ties are uniform. Structural resistance
computations also matched the predicted classes, barriers and selection
on $529$ strategic instances ($1{,}602$ runs) and $149$ static instances
($450$ runs), with two to five households, sizes two to four, empty or
nonempty pools, and varied incentive and resistance parameters. The archive
uses scaled rational costs and floating-point graph routines; independent
Fraction checks cover $w>c$ on four families and neutral boundaries.

\emph{Exponents} (Fig.~\ref{fig:exponents}). We first check the exponents themselves. Along
$d=\varepsilon=\theta$, $\eta=1$ and $\lambda=\log(1/\theta)$,
successive-point secants approach barriers $3,2,4$ on the path and $3,2,5$
on the star. The last secants are $3.022,2.001,4.000$ and
$3.010,2.005,5.000$, respectively. Placement ratios cross one near
$1/\theta=82$ (path) and $193$ (star); sharing/static ratios cross near
$115$ and $106$. These prefactor-dependent crossovers belong to the joint scaling, not to
fixed-rate efficacy sweeps.

\emph{Sharing at fixed rates} (Fig.~\ref{fig:regime}a--c). Exponents rank designs only as $\theta\to0$, so we next compare durations
at fixed rates. On the
recorded grid $d\in\{1,0.3,0.1,0.03,0.01\}$ and
$\eta\in[0.3,10^4]$, sharing beats the same static independent-set design
above interpolated thresholds $2.4$--$4.5$ on the path and $2.3$--$4.0$
on the star. For the random ensemble, tested at $d\in\{1,0.1,0.01\}$,
the geometric mean crosses near $\eta=5.1$--$5.3$, and all $60$ draws
favor sharing at the seven tested revision rates from $10$ to $10^4$.
At $\eta=10^4$, geometric-mean gains are $3.1$--$14.4$; slow revisions
at $\eta=0.3$ instead favor static assignment. Timely uptake matters: slow occupancy revisions can outweigh the sharing
gain.

\emph{Placement at fixed rates} (Fig.~\ref{fig:regime}e--g). Given fast revisions, we next ask where units should go.
Degree-first wins on the path and star at the tested $d\ge0.3$.
For $d\le0.1$, independent-set placement has a window at moderately fast
revisions, with maximum gains $2.0$ (path) and $2.5$ (star). At $d=0.1$
the window closes again near $\eta=210$ and $2600$, respectively.
On random graphs at $d=0.01$, the geometric-mean window is approximately
$\eta=12$--$174$. Independent-set placement strictly wins on $29$, $36$
and $23$ of $60$ draws at $\eta=10,30,100$; coincident choices tie.
At $d=1$, degree-first is never worse on this sample. Thus exponent-optimal
placement need not minimize finite-rate duration.

\emph{Larger networks} (Fig.~\ref{fig:regime}d,h). Exact durations confine these maps to small graphs. For $25$
two-person households, even the two-unit count chain has
$4.6\times10^{12}$ states. We therefore evaluate exact exponents on $40$
connected $G(25,p)$ graphs per $p\in\{1/2,0.15\}$ and budgets
$r=1,\dots,25$. Optimal placement gains $\min\{r,\alpha(H)\}$ powers of
$1/\theta$ over static assignment; its mean gain saturates at $5.85$ and
$11.5$, respectively. The peak mean deficit $b_{\rm deg}-b_{\rm opt}$ is
$3.3$ powers at $r=6$ and $5.3$ at $r=12$.

\emph{Investment decisions} (Table~\ref{tab:decisions}). Finally, we test whether the regime map guides two-unit investment. On $40$ further
graphs with four or five households of two or three members, we evaluate
all $319$ admissible two-unit capacity vectors, including $47$ designs with
both units in one household. The sampler excluded equal-$\alpha$ split-pair
instances and count chains above $2200$ states; Table~\ref{tab:decisions}
describes this filtered population. The degree score is
$\sum_vk_v\deg_H(v)$, with the same tie priorities. Independent-set-first
has lower geometric-mean regret at $(\eta,d)=(30,0.03)$, while degree-first
wins at $(30,0.3)$ and $(1,0.03)$. Co-located designs are numerical optima
in $0$, $3$ and $4$ instances, respectively. The regime map predicts the
better heuristic in these tests.

\begin{table}[t]
\centering
\caption{Two-unit investment on $40$ filtered random instances. Success
is expected selection of a numerical optimum under uniform final policy
ties (relative tolerance $10^{-12}$). Regret averages $T_{\rm rule}/T_{\rm opt}$
over those ties, then takes the geometric mean across instances.}
\label{tab:decisions}
\begin{tabular}{lcccc}
\toprule
& \multicolumn{2}{c}{independent-set-first} & \multicolumn{2}{c}{degree-first}\\
$(\eta,d)$ & success (\%) & regret & success (\%) & regret\\
\midrule
$(30,0.03)$ & $59.2$ & $1.23$ & $15.8$ & $1.68$\\
$(30,0.3)$ & $8.8$ & $1.82$ & $68.1$ & $1.20$\\
$(1,0.03)$ & $2.5$ & $2.09$ & $65.2$ & $1.13$\\
\bottomrule
\end{tabular}
\end{table}

\section{Conclusion}
Autonomous sharing of strictly underfull reusable pools has exact
persistence exponent $N-\sum_vk_v-\alpha(H[P])$ in the stated rare-event
regime. A voluntary hand-off saves a recovery, making a first unit worth
up to two at the exponent level. Static assignment lacks this gain;
instantaneous admission rules can instead suppress entry into the
persistent phase. Finite-rate comparisons reveal where the asymptotic
placement criterion helps and where hubs or bridges remain better choices.

Future work will seek general entry-and-escape bounds and finite-rate risk
certificates, then optimize opening, sizing and incentives with
heterogeneous costs. Probability-certified control under interval transition
bounds \cite{lin2023timewindows} motivates uncertain-rate certification.
Reprocessing delays and sparse household contacts would test the mechanism
beyond the present idealizations.

\section*{Acknowledgment}
Generative AI tools (OpenAI ChatGPT and Anthropic Claude) were used to draft
text in all sections, to proof check in Sections~IV and~V, and to write code
for Section~VI and the figures. The corresponding author is responsible for
the final content.

\bibliographystyle{IEEEtran}
\bibliography{references}
\end{document}